\documentclass[11pt]{article}
\usepackage[margin=1in]{geometry}
\usepackage{mathtools,amssymb,amsthm}
\usepackage{tikz}
\usetikzlibrary{arrows.meta}
\usepackage{caption}
\usepackage{natbib}
\usepackage{microtype}
\usepackage[hidelinks,hypertexnames=false]{hyperref}
\allowdisplaybreaks
\newtheorem{theorem}{Theorem}
\newtheorem{lemma}{Lemma}
\newtheorem{proposition}{Proposition}

\def\poly{\mathrm{poly}}
\newcommand{\tw}{\operatorname{tw}}
\newcommand{\bag}{\operatorname{bag}}
\newcommand{\dist}{\operatorname{dist}}
\newcommand{\wh}{\mathsf{W[1]}}
\newcommand{\enc}{\mathcal{L}}
\newcommand{\subhead}[1]{\smallskip\noindent\textbf{#1.}\enspace}

\definecolor{bccInk}{HTML}{263445}
\definecolor{bccTeal}{HTML}{0B8F83}
\definecolor{bccBlue}{HTML}{285FC6}
\definecolor{bccGray}{HTML}{8C9AAF}
\definecolor{bccRed}{HTML}{BA5558}
\colorlet{ink}{bccInk}
\colorlet{accent}{bccBlue}

\title{Algorithms for Minimum-Sum Disjoint Paths in Undirected Graphs}
\author{Jingyang Zhao\thanks{Kyung Hee University. Email: \texttt{jingyangzhao1020@gmail.com}.}
\and
Mingyu Xiao\thanks{University of Electronic Science and Technology of China. Email: \texttt{myxiao@uestc.edu.cn}.}}
\date{}

\begin{document}
\maketitle
\begin{abstract}
We give a deterministic algorithm for finding disjoint paths of minimum total length connecting $k$ prescribed terminal pairs in an undirected graph, handling both vertex and edge disjointness and nonnegative rational lengths. Its running time is $N^{2^{O(k^2)}}\mathrm{poly}(\mathcal{L})$, where $N$ counts vertices and edges and $\mathcal{L}$ is the input bit length; thus both versions are polynomial-time solvable for every fixed $k$. To achieve this, we combine directed edges with distinct tails and keep one cheapest partial solution for each size, flow balance and region defined by distances. We bound the number of marks used to define the regions in terms of $k$ and the maximum treewidth of simple graphs with vital linkages of at most $k$ paths by extracting a grid from short connections between optimal paths. On the other hand, known lower bounds for finding disjoint paths that are individually shortest imply that the decision version of our problem is $\mathsf{W[1]}$-hard parameterized by $k$.
\end{abstract}

\section{Introduction}\label{sec:intro}
Let $G$ be an undirected multigraph with $n$ vertices, $m$ edges and lengths $c(e)\in\mathbb Q_{\ge0}$. Given $k\ge1$ terminal pairs $(s_i,t_i)$, the \emph{minimum-sum disjoint paths problem (MSDP)} asks for a simple $s_i$--$t_i$ path $P_i$ for each $i$, minimizing $\sum_{i=1}^k c(P_i)$ subject to one of two disjointness requirements, where $c(P_i)=\sum_{e\in E(P_i)}c(e)$.

In the \emph{minimum-sum vertex-disjoint paths problem (MS-V-DP)}, the $2k$ terminals are distinct and the paths share no vertex. In the \emph{minimum-sum edge-disjoint paths problem (MS-E-DP)}, the paths satisfy $E(P_i)\cap E(P_j)=\varnothing$ for $i\ne j$. 
We call a feasible family a \emph{linkage}. Write $N=n+m$ and let $\enc$ be the total bit length of the input.

A vertex-disjoint linkage is \emph{vital} if it spans its graph and is the only vertex-disjoint linkage for its pairs, even allowing alternatives that omit vertices. Let $\ell(k)$ be the maximum treewidth $\tw(G^{\prime})$ over all simple graphs $G^{\prime}$ with a vital linkage of at most $k$ paths.

\begin{theorem}\label{th:main}
For either version of the MSDP, there exists a deterministic algorithm that finds an optimum or reports infeasibility in time
\[
             N^{(k+1)^{O(k)}(\ell(k)+1)^{O(1)}}\poly(\enc).
\]
\end{theorem}

The algorithm is uniform in $k$ and does not require $\ell(k)$ as input. The Vital Linkage Theorem of \citet{journal:robertson:JCTB:09} implies that $\ell(k)$ is finite, and \citet{journal:cavallaro:ARXIV:26} proved $\ell(k)\le 2^{\poly(k)}$. Moreover, the tight bound $\ell(k)=2^{\Theta(k^2)}$ of \citet[Theorem~1]{journal:zhao:HEXAGON:26} gives the explicit running time $N^{2^{O(k^2)}}\poly(\enc)$.

\subsection{Background and the lower bound}\label{sec:hard}

\citet{journal:robertson:JCTB:95} showed how to decide in $f_1(k)n^3$ time whether a vertex-disjoint linkage exists; the dependence on graph size was subsequently improved to $f_2(k)n^2$ time by \citet{journal:kawarabayashi:JCTB:12} and to $f_3(k)m^{1+o(1)}$ time by \citet{conference:korhonen:FOCS:24}, for computable functions $f_1,f_2,f_3$. For the MSDP with two pairs and unit lengths, \citet{journal:bjorklund:SICOMP:19} gave randomized polynomial-time algorithms for both versions. \citet{conference:bjorklund:STOC:22} later improved the time to $\tilde{O}(n^{3+\omega})$ for computing the optimum value in the MS-V-DP, where $\omega$ is the matrix multiplication exponent and $\tilde{O}$ hides polylogarithmic factors in $n$. The polynomial-time solvability of the MS-V-DP for fixed $k\ge3$ in general undirected graphs and the existence of a deterministic polynomial-time algorithm for $k=2$ remained open~\citep{conference:choudhary:ITCS:26}.

For planar graphs, special cases of the MS-V-DP have been solved with all terminals on one face \citep{journal:kobayashi:DOPT:10,misc:erickson:PREPRINT:17,conference:datta:FSTTCS:18} or all but one on one face \citep{conference:kobayashi:ISAAC:22}. Other special cases include the infinite rectangular grid \citep{conference:mari:SODA:24} and subclasses of chordal graphs \citep{journal:menashe:TCS:26}.

In directed graphs, even deciding feasibility for two vertex-disjoint paths is NP-complete, whereas on directed acyclic graphs (DAGs) the MS-V-DP is polynomial-time solvable for fixed $k$ \citep{journal:fortune:TCS:80}. For directed planar graphs, \citet{journal:colin:TALG:11} solved the MS-V-DP in polynomial time for arbitrary $k$ with all sources on one face and all targets on a distinct face.

\subhead{Lower bound}
A related problem is the disjoint shortest paths problem (DSP), which asks for pairwise vertex-disjoint or edge-disjoint paths, each shortest between its endpoints \citep{conference:lochet:SODA:21,journal:chitnis:TCS:26,conference:choudhary:ITCS:26,journal:cao:ARXIV:26,journal:lochet:ARXIV:26,journal:amiri:ARXIV:26}. It reduces to the MSDP on the same graph and terminal pairs: assuming each pair is connected, such paths exist if and only if the minimum total length equals $\sum_{i=1}^k \dist_G(s_i,t_i)$, where $\dist_G(s_i,t_i)$ denotes the shortest-path distance between $s_i$ and $t_i$ in $G$. Thus, known lower bounds for the DSP also apply to the MSDP. In particular, \citet{journal:bentert:SIDMA:23} showed that the vertex-disjoint version of the DSP is $\wh$-hard parameterized by $k$ (ruling out $f(k)n^{O(1)}$-time algorithms unless $\mathsf{FPT}=\wh$), even on unweighted graphs. \citet{journal:chitnis:TCS:26} further showed that, under the Exponential Time Hypothesis (ETH), the vertex-disjoint version admits no $f(k)n^{o(k)}$-time algorithm for any computable function $f$, and also considered the edge-disjoint version; note, however, that a recent preprint claims to refute the ETH~\citep{misc:openai:PREPRINT:26}.

\begin{figure}[!t]
\centering
\begin{tikzpicture}[x=1pt,y=-1pt,
  flow/.style={->,>=Stealth,draw=ink,line width=.83pt,rounded corners=3pt},
  route/.style={font=\sffamily\footnotesize,align=center,inner sep=1.7pt,fill=white,text=ink},
  txt/.style={anchor=west,inner sep=0pt,text=ink,font=\footnotesize},
  note/.style={anchor=north west,inner sep=0pt,text width=153pt,align=left,font=\small,text=ink},
  head/.style={anchor=west,inner sep=0pt,font=\sffamily\bfseries\small,text=ink}]
\node[head] at (28,0) {The algorithm (Sections~\ref{sec:reduction}--\ref{sec:output})};
\node[head] at (300,0) {Correctness and running time};
\draw[bccGray!65,line width=.55pt] (286,-6)--(286,255);
\newcommand{\flowitem}[4]{%
  \filldraw[rounded corners=3pt,fill=bccBlue!4,draw=bccBlue!57,line width=.65pt]
      (28,#2-17) rectangle (246,#2+17);
  \fill[bccBlue] (44,#2) circle[radius=9pt];
  \node[font=\sffamily\bfseries\small,text=white,inner sep=0pt] at (44,#2) {#1};
  \node[head] at (60,#2-5.7) {#3};
  \node[txt] at (60,#2+6.3) {#4};
}
\flowitem{1}{29}{\hyperref[sec:reduction]{Reduce to vertex-disjoint paths}}{Use a line graph for the edge version.}
\flowitem{2}{81}{\hyperref[sec:states]{Enumerate states}}{List sizes, regions and balances.}
\flowitem{3}{133}{\hyperref[sec:merge]{Combine outgoing edges}}{Check disjoint tails and add balances.}
\flowitem{4}{185}{\hyperref[sec:prune]{Prune the candidates}}{Keep a cheapest candidate per entry.}
\flowitem{5}{237}{\hyperref[sec:output]{Recover an optimum}}{Remove cycles and map the paths back.}
\draw[flow] (137,46)--(137,64);
\draw[flow] (137,98)--(137,116);
\draw[flow] (137,150)--(137,168);
\node[route,anchor=west] at (142,159) {Candidate};
\draw[flow] (28,185)--(10,185)--(10,133)--(28,133);
\node[route] at (10,159) {Next\\size};
\draw[flow] (246,133)--(265,133)--(265,237)--(246,237);
\node[route] at (265,185) {Target\\balance};
\draw[bccGray!65] (300,70)--(454,70);
\draw[bccGray!65] (300,134)--(454,134);
\draw[bccGray!65] (300,198)--(454,198);
\node[head] at (300,18) {\hyperref[sec:states]{Section~\ref*{sec:states}\enspace Flow balance}};
\node[note] at (300,28) {Distinct tails enforce disjointness at the target balance.};
\node[head] at (300,82) {\hyperref[sec:correctness]{Section~\ref*{sec:correctness}\enspace Safe pruning}};
\node[note] at (300,92) {One order of merges preserves the optimum at every cut.};
\node[head] at (300,146) {\hyperref[sec:intervals]{Sections~\ref*{sec:intervals}--\ref*{sec:structure}\enspace Few marks}};
\node[note] at (300,156) {Short connections determine which vertices to mark.};
\node[head] at (300,210) {\hyperref[sec:uniform]{Section~\ref*{sec:uniform}\enspace Running time}};
\node[note] at (300,220) {A finite test bounds the number of marks without using $\ell(k)$ as input.};
\end{tikzpicture}
\caption{Steps~3 and~4 process candidates by increasing number of tails. Step~5 uses the cheapest candidate of the target balance over all sizes.}
\label{fig:overview}
\end{figure}
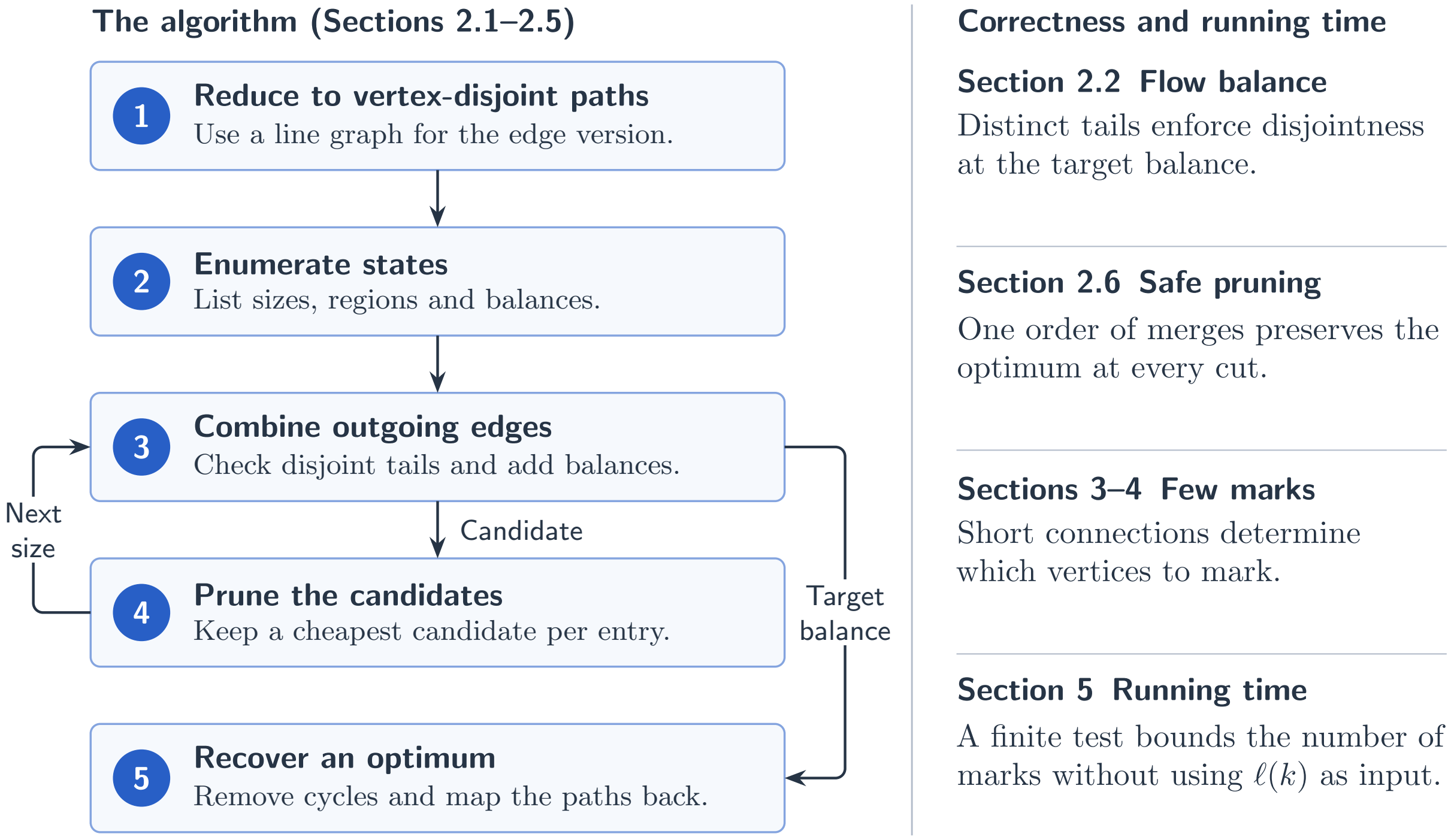

\subsection{Algorithm overview and proof roadmap}\label{sec:overview}
We first reduce the MS-E-DP to the MS-V-DP and direct each path from source to sink. An edge $x\to y$ on path $i$ contributes $+1$ at $(i,x)$ and $-1$ at $(i,y)$. These contributions sum to the \emph{balance}, so the contributions at internal vertices cancel along a path. We merge partial solutions with disjoint sets of tails by adding their balances and costs. At the target balance, with $+1$ at $(i,s_i)$ and $-1$ at $(i,t_i)$ for each $i$, and zero elsewhere, distinct tails enforce vertex disjointness (Figure~\ref{fig:overview}).

\begin{figure}[!t]
\centering
\begin{tikzpicture}[x=1.83cm,y=1cm,>=Stealth,font=\small,
 pt/.style={circle,inner sep=1.45pt,fill=ink},weight/.style={fill=white,inner sep=1.25pt,font=\footnotesize}]
\fill[bccBlue!6,rounded corners=8pt] (-.34,1.25) rectangle (3.27,2.28);
\fill[bccTeal!7,rounded corners=8pt] (-.23,-.30) rectangle (2.23,.64);
\foreach \p/\x/\y in {s/0/1.68,x/1/1.68,y/2/1.68,z/3/1.68,u/4/1.68,t/5/1.68,l/0/0,w/1/0,r/2/0}
 \coordinate (\p) at (\x,\y);
\foreach \a/\b/\c in {s/x/3,x/y/3,y/z/1,z/u/1}
 \draw[->,very thick,bccBlue,shorten >=2pt] (\a)--node[weight]{\c}(\b);
\foreach \a/\b/\c in {s/w/2,w/y/2}
 \draw[->,thick,bccRed,dashed,shorten >=2pt] (\a)--node[weight]{\c}(\b);
\draw[bccTeal!90!black,very thick] (l)--node[weight]{1}(w)--node[weight]{1}(r) (u)--node[weight]{1}(t);
\foreach \p/\name in {s/s_1,x/x,y/y,z/z,u/u,t/t_1,l/s_2,w/w,r/t_2}
 \node[pt,label=above:{$\name$}] at (\p) {};
\draw[ink,line width=.8pt,fill=white] (z) ++(-.058,-.105) rectangle ++(.116,.21);
\node[below,ink,font=\footnotesize] at (3,1.42) {mark};
\node[align=left,anchor=west] at (2.68,.25) {Both choices start at $s_1$\\and end at $u$.};
\end{tikzpicture}
\caption{The four blue arcs cost eight. Replacing $x$ by $w$ saves two but blocks the second path. The square marks $z$ as in Section~\ref{sec:prune}.}
\label{fig:example}
\end{figure}
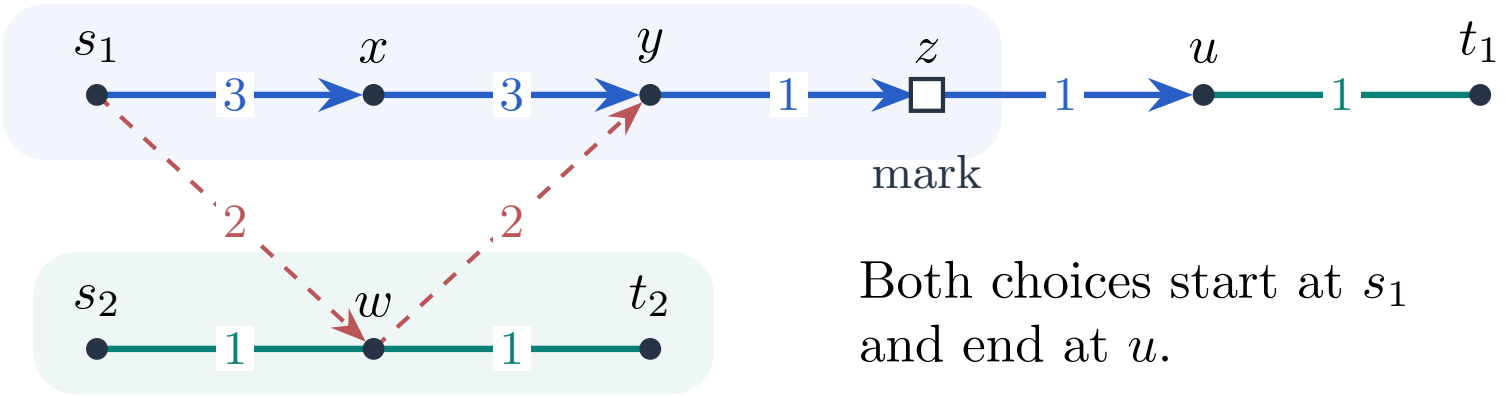

\subhead{Reserving room for a completion}
Size and balance alone do not tell us which partial solution to keep. Consider the four blue arcs $s_1\to x\to y\to z\to u$ in Figure~\ref{fig:example}, of cost $3+3+1+1=8$. Replacing $s_1\to x\to y$, of cost $3+3=6$, by $s_1\to w\to y$, of cost $2+2=4$, saves two units and preserves the size and balance, but it occupies the only neighbor of $s_2$.

We guess a few marked vertices and two sets of anchors. After deleting the marks, we reserve for each side the vertices strictly closer to its own anchors, and we assign the marks separately. For each size, balance and guess, we then keep a cheapest candidate whose tails lie in the reserved region. In the example, with $z$ marked on one side, $s_1,y$ as anchors on that side and $u,t_1,s_2,t_2$ as anchors on the other, the region may include $s_1,x,y,z$ and exclude $w$. Only the tail of $z\to u$ must belong to it.

\subhead{Preserving the optimum}
To ensure that the dynamic program retains the optimum, it suffices to find one order of merges with a suitable guess at every cut (Section~\ref{sec:correctness}). Section~\ref{sec:intervals} obtains this order from a tree decomposition of a graph $R$ obtained by adding edges representing retained short connections to the paths. However, some connections cannot be used together, so Section~\ref{sec:structure} counts these conflicts and applies the Grid Lemma of \citet{journal:zhao:HEXAGON:26} to bound $\tw(R)$. Finally, Section~\ref{sec:uniform} computes a sufficient bound $d$ on the number of marks without constructing $R$.

\section{The algorithm and its correctness}\label{sec:algorithm}
We follow Figure~\ref{fig:overview} with a mark bound $d\ge k$. Section~\ref{sec:correctness} states what it must guarantee, and Section~\ref{sec:uniform} shows how to compute a sufficient bound.

\subsection{Step 1. Reduce to vertex-disjoint paths}\label{sec:reduction}

We discard loops, and in the MS-E-DP, we connect each pair with $s_i=t_i$ by the empty path and remove it. We continue to write $k$ for the number of remaining pairs, stopping if $k=0$ and using a shortest-path search if $k=1$. We reject if $k$ exceeds the number of remaining edges, since each remaining path needs an edge.

Next, we keep a shortest edge of each parallel class in the MS-V-DP and the $k$ shortest in the MS-E-DP, or all edges if there are fewer. Indeed, in the MS-V-DP, vertex disjointness permits at most one path to use a class. In the MS-E-DP, each simple path uses at most one edge from each class, so the $k$ paths use at most $k$ edges from any class. We can therefore reassign all uses to distinct retained edges without increasing the cost, matching the used edges in nondecreasing order of length to the same number of shortest retained edges.

\begin{figure}[!t]
\centering
\begin{tikzpicture}[x=1pt,y=1pt,
  dot/.style={circle,fill=ink,inner sep=0pt,minimum size=4.4pt},
  leaf/.style={circle,draw=ink,fill=white,inner sep=0pt,minimum size=5pt,line width=.75pt},
  tag/.style={font=\small,inner sep=1.3pt,text=ink},
  ttl/.style={font=\sffamily\bfseries\small,inner sep=0pt,text=ink}]
\definecolor{pathteal}{HTML}{08766D}
\node[ttl] at (94,88) {Original graph with pendant edges};
\node[ttl] at (352,88) {Vertex-disjoint paths in $H$};
\draw[bccBlue,line width=1.55pt] (45,60)--(94,35)--(143,60);
\draw[pathteal,line width=1.55pt] (45,10)--(94,35)--(143,10);
\foreach \i/\h/\tone in {1/60/bccBlue,2/10/pathteal}{
  \draw[\tone,line width=1.4pt,dashed] (7,\h)--(45,\h) (143,\h)--(181,\h);
  \node[leaf] at (7,\h) {};
  \node[leaf] at (181,\h) {};
  \node[dot] at (45,\h) {};
  \node[dot] at (143,\h) {};
  \node[tag,above] at (25,\h+1) {$a_{\i}$};
  \node[tag,above] at (163,\h+1) {$b_{\i}$};
  \node[tag,below] at (45,\h-3) {$s_{\i}$};
  \node[tag,below] at (143,\h-3) {$t_{\i}$};
}
\node[dot] at (94,35) {};
\node[tag,right] at (102,35) {$x$};
\node[tag] at (74,57) {$e_1$};
\node[tag] at (114,57) {$f_1$};
\node[tag] at (74,13) {$e_2$};
\node[tag] at (114,13) {$f_2$};
\draw[->,>=stealth,ink,line width=.95pt] (203,35)--(242,35);
\draw[gray!74,line width=.7pt] (323,60)--(323,10) (381,60)--(381,10)
  (323,60)--(381,10) (381,60)--(323,10);
\foreach \i/\h/\tone in {1/60/bccBlue,2/10/pathteal}{
  \draw[\tone,line width=1.55pt] (265,\h)--(439,\h);
  \foreach \xp/\lab in {265/a,323/e,381/f,439/b}{
    \node[dot] at (\xp,\h) {};
    \ifnum\i=1
      \node[tag,above] at (\xp,\h+2) {$\lab_{\i}$};
    \else
      \node[tag,below] at (\xp,\h-2) {$\lab_{\i}$};
    \fi
  }
}
\end{tikzpicture}
\caption{The line graph reduction in Step~1. The two paths on the left share $x$ but no edge. On the right they use disjoint vertex sets. Thin gray edges record the other adjacencies at $x$.}
\label{fig:reduction}
\end{figure}
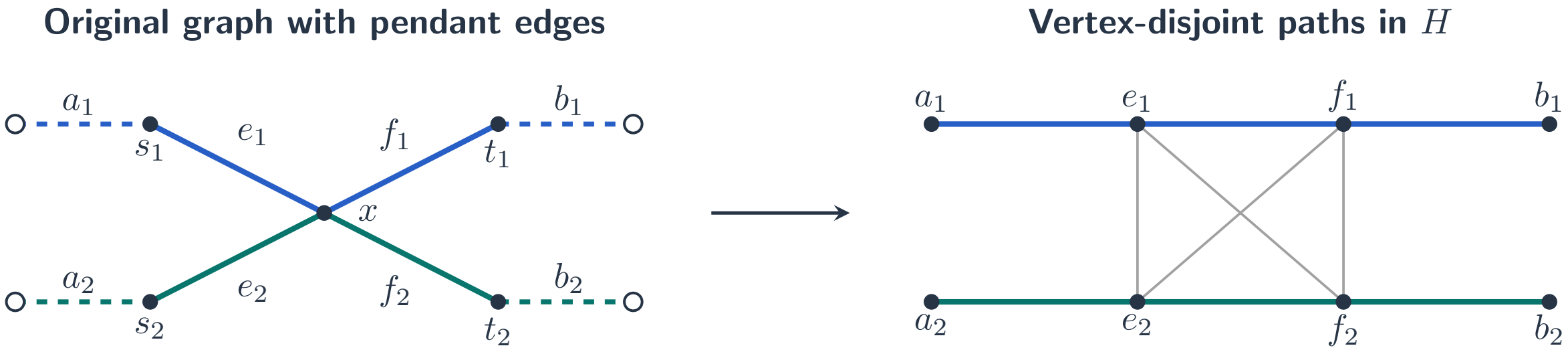

\subhead{The line graph reduction}
For each pair $(s_i,t_i)$ in the MS-E-DP, we attach a new leaf at $s_i$ by an edge $a_i$ and a new leaf at $t_i$ by an edge $b_i$, both of length zero, so each terminal occurrence gets its own edge. In the simple line graph $H$ of this augmented graph, two distinct edges $e,f$ give adjacent vertices if they share an endpoint, with one adjacency even when they are parallel, and we give the adjacency $ef$ length $c(e)+c(f)$. The new pairs are $(a_i,b_i)$, where $a_i,b_i$ now denote the corresponding vertices of $H$ (Figure~\ref{fig:reduction}).

To prove equivalence, we first extend each original path by its two pendant edges; reading off the edge sequences then gives vertex-disjoint paths in $H$ and doubles the total cost. Indeed, an augmented path with edge sequence $a_i,e_1,\ldots,e_{r-1},b_i$ becomes a path in $H$ of cost $2\sum_{j=1}^{r-1}c(e_j)$, since $a_i,b_i$ have length zero. Conversely, write the vertices of a path in $H$ as the corresponding edges $e_0=a_i,e_1,\ldots,e_r=b_i$ of the augmented graph, where $r\ge2$ since $s_i\ne t_i$. In a vertex-disjoint linkage in $H$, no internal $e_j$ is one of the added pendant edges, since the other pendant edges are terminals of the other paths. For each $1\le j\le r$, we choose a common endpoint $u_j$ of $e_{j-1}$ and $e_j$; since $a_i,b_i$ are pendant edges, $u_1=s_i$ and $u_r=t_i$. For $1\le j<r$, we traverse $e_j$ if $u_j\ne u_{j+1}$ and stay put otherwise. Then the walks use disjoint edge sets and cost at most half the line-graph total, since each traversed edge contributes its length to both adjacent edges of the path in $H$. Erasing closed subwalks gives the required paths, proving optimality of the reduction.

\subhead{Size and tie-breaking}
In the MS-V-DP, let $H$ be the graph remaining after the removal of loops and parallel edges. We write $v=|V(H)|$ in either version. Then $v\le n$ in the MS-V-DP, while in the MS-E-DP the line graph has at most $\min\{m,k\binom n2\}+2k$ vertices. Since $k\le m$ and $n\ge2$, we have $m+2k\le3N$ and $k\binom n2+2k\le kn^2$. Thus in either case $v\le\min\{3N,kn^2\}$. Reject if $v<2k$, since a vertex-disjoint linkage requires $2k$ distinct terminals. Write $(s_i,t_i)$ for the pairs in $H$ and $T$ for their $2k$ terminals.

To break ties and ensure a unique optimum, we multiply all lengths in $H$ by the product of their denominators, index the $m_H$ edges of $H$ from $0$ to $m_H-1$, and replace integer length $w_j$ by $2^{m_H}w_j+2^j$. Then the added terms sum to at most $\sum_{j=0}^{m_H-1}2^j=2^{m_H}-1$ on each linkage, and the new lengths are positive and have polynomial bit length. Indeed, $H$ has polynomially many edges with polynomial-bit lengths, so the sum of the bit lengths of their denominators, and hence the bit length of their product, is polynomial in the input size. A difference of at least one between integer linkage costs contributes at least $2^{m_H}$ after scaling, while the added terms contribute less than $2^{m_H}$ to either linkage. Thus strict comparisons are preserved. Moreover, among linkages with the same integer cost, distinct edge sets have distinct sums of the added powers of two. Since the edge set determines a vertex-disjoint linkage with distinct terminals, the optimum is unique whenever feasible. We use these perturbed lengths below.

\subsection{Step 2. Enumerate states}\label{sec:states}
\noindent\textbf{Outgoing edges and balances.}\enspace For each $i\in[k]=\{1,\ldots,k\}$ and orientation $x\to y$ of an edge of $H$, allow the choice $(i,x,y)$ if $x$ is a nonterminal or $s_i$, and $y$ is a nonterminal or $t_i$. It has cost $c(xy)$. A \emph{candidate} $X$ is a nonempty set of choices with distinct tails $x$ across all indices $i$. For example, $(i,x,y)$ and $(j,x,z)$ cannot both belong to a candidate, even when $i\ne j$. Write $D(X)=\{x:(i,x,y)\in X\}$ for its set of tails. Since tails are distinct, $|D(X)|=|X|$. With $\mathbf e_{i,x}$ denoting a unit vector in $\mathbb Z^{[k]\times V(H)}$, put
\[
 \partial X=\sum_{(i,x,y)\in X}(\mathbf e_{i,x}-\mathbf e_{i,y}),
 \qquad
 b=\sum_{i=1}^k(\mathbf e_{i,s_i}-\mathbf e_{i,t_i}).
\]
The cost of $X$ is $c(X)=\sum_{(i,x,y)\in X}c(xy)$. For every $i\in[k]$, $\sum_{x\in V(H)}(\partial X)_{i,x}=0$, since each choice of index $i$ contributes one $+1$ and one $-1$. We seek a candidate of \emph{target balance} $b$.

\begin{lemma}\label{lem:balance}
A candidate $X$ with $\partial X=b$ consists of the required paths directed from source to sink, possibly together with disjoint directed cycles. The cycles can be removed. Conversely every linkage gives a candidate of balance $b$ and the same cost.
\end{lemma}
\begin{proof}
At a nonterminal, the incoming and outgoing counts agree for each $i$. Distinct tails thus force each used nonterminal to have one incoming and one outgoing arc of the same index. At the terminals, the terminal rules and $\partial X=b$ force one arc out of $s_i$ and one into $t_i$, both of index $i$, while no arc enters $s_i$ or leaves $t_i$. Therefore, following the arcs from $s_i$ must lead to $t_i$, since entering a cycle would give a second incoming arc. The remaining components are then disjoint directed cycles, possibly of length two. Each directed cycle has zero balance, so deleting the cycles preserves balance $b$ and cannot increase the cost. Conversely, orienting every path from $s_i$ to $t_i$ gives balance $b$ by cancellation and preserves its cost.
\end{proof}

\subhead{Reserving the two regions}To distinguish candidates that leave different room for completion, we use distance-defined regions. A guess $g=(M_A,M_B,S_A,S_B)$ consists of four pairwise disjoint subsets of $V(H)$. We call $M=M_A\cup M_B$ the marks and $S=S_A\cup S_B$ the anchors. Require
\[
            |M|\le d,\qquad T\setminus M\subseteq S,\qquad |S\setminus T|\le2d.
\]
In $H-M$, set $D_A(x)=\min_{u\in S_A}\dist_{H-M}(x,u)$ and $D_B(x)=\min_{u\in S_B}\dist_{H-M}(x,u)$, taking distances to unreachable vertices and minima over empty sets to be $\infty$. We then define
\[
  U_g=M_A\cup\{x\in V(H-M):D_A(x)<D_B(x)\}.
\]
For the swapped guess $g^{\prime}=(M_B,M_A,S_B,S_A)$, the region is $U_{g^{\prime}}=M_B\cup\{x\in V(H-M):D_B(x)<D_A(x)\}$. Hence $U_g\cap U_{g^{\prime}}=\varnothing$. Ties belong to neither, including vertices unreachable from both anchor sets.

\subhead{Table entries} For each state $(a,g,\beta)$, we create an entry $\mathsf T[a,g,\beta]$. Here $a\in\{1,\ldots,v\}$ and $\beta\in\mathbb Z^{[k]\times V(H)}$ satisfies $\beta_{i,x}=0$ for all $x\notin M\cup S$ and $i\in[k]$. For each $x\in M\cup S$, the coordinates satisfy $\beta_{i,x}\in\{-1,0,1\}$ and $\sum_{i=1}^k|\beta_{i,x}|\le1$. A candidate $X$ qualifies for this entry exactly when
\begin{equation}\label{eq:test}
        |X|=a,\qquad D(X)\subseteq U_g,\qquad \partial X=\beta.
\end{equation}
The region restricts only tails: each $(i,x,y)\in X$ must have $x\in U_g$, while $y$ may lie outside $U_g$. Each entry starts empty and can store one candidate with its cost.

\subsection{Step 3. Build candidates}\label{sec:merge}
We process sizes $a=1,\ldots,v$ in order, noting that every candidate satisfies $1\le |X|=|D(X)|\le |V(H)|=v$. At size one, we generate all singletons $\{(i,x,y)\}$ of allowed choices. At size $a>1$, we try every pair of nonempty entries with sizes $a_1,a_2\ge1$ and $a_1+a_2=a$, and merge their candidates $X,Y$ whenever $D(X)\cap D(Y)=\varnothing$. Since $D(X)\cap D(Y)=\varnothing$ implies $X\cap Y=\varnothing$, the union satisfies $|X\cup Y|=a$, $c(X\cup Y)=c(X)+c(Y)$ and $\partial(X\cup Y)=\partial X+\partial Y$. For instance, consecutive choices $x\to y$ and $y\to z$ on path $i$ contribute $(\mathbf e_{i,x}-\mathbf e_{i,y})+(\mathbf e_{i,y}-\mathbf e_{i,z})=\mathbf e_{i,x}-\mathbf e_{i,z}$.

Whenever a generated candidate has balance $b$, update the cheapest such candidate recorded for Step~5. This can occur only for $a\ge k$, since each $s_i$ requires an outgoing choice. Pass all candidates generated at size $a$ to Step~4 before advancing to size $a+1$.

\subsection{Step 4. Keep one candidate per state}\label{sec:prune}
For each entry, we keep a cheapest generated candidate satisfying~\eqref{eq:test}, if any, noting that a single candidate may occupy several entries.

\subhead{Example}
In Figure~\ref{fig:example}, take $a=4$, $M_A=\{z\}$, $M_B=\varnothing$, $S_A=\{s_1,y\}$ and $S_B=\{u,t_1,s_2,t_2\}$. This guess satisfies the bounds: $|M|=1\le d$, $T\setminus M\subseteq S$ and $|S\setminus T|=2\le2d$. Before tie-breaking, $D_A(x)=3<6=D_B(x)$, $D_A(y)=0<3=D_B(y)$, and $D_B(w)=1<2=D_A(w)$. Because these strict inequalities survive the perturbation, the region permits tails $s_1,x,y,z$ and excludes $w$. The balance at $u$ is allowed because $u$ is an anchor, even though $u\notin U_g$. The blue candidate $X=\{(1,s_1,x),(1,x,y),(1,y,z),(1,z,u)\}$ has balance $\mathbf e_{1,s_1}-\mathbf e_{1,u}$ and therefore qualifies for $\mathsf T[4,g,\mathbf e_{1,s_1}-\mathbf e_{1,u}]$. In contrast, the cheaper candidate $X^{\prime}$ obtained by replacing $x$ with $w$ has $\partial X^{\prime}=\partial X$ and $D(X^{\prime})=\{s_1,w,y,z\}$, so it does not qualify, since $w\notin U_g$. Before tie-breaking, the costs of $X$ and $X^{\prime}$ are eight and six, respectively.

\subsection{Step 5. Recover an optimum}\label{sec:output}
If no candidate was recorded, we report infeasibility. Otherwise, we remove any cycles from the cheapest recorded candidate $X$ by Lemma~\ref{lem:balance} to obtain a linkage in $H$ of cost at most $c(X)$, and map it back to $G$ by undoing Step~1.

\subsection{Correctness of the pruning rule}\label{sec:correctness}
Suppose $H$ has a linkage. Let $F=P_1\cup\cdots\cup P_k$ be the unique optimum after Step~1. We use $F$ both for the paths and for the corresponding candidate. By Lemma~\ref{lem:balance} and positivity, removing any cycles from a candidate of balance $b$ reduces its cost, so $F$ is the unique cheapest candidate of balance $b$.

\subhead{Marked cuts}
Call the vertices of $F$ \emph{positions} and its edges \emph{links}. An \emph{interval} consists of consecutive positions on one path. For $x$ in an interval $I$ with ends $u,v$, let the \emph{margin} $m_I(x)$ be the length along $I$ from $x$ to its nearer end, namely $m_I(x)=\min\{c(I[u,x]),c(I[x,v])\}$, where $I[u,x]$ denotes the subpath of $I$ between $u$ and $x$. A \emph{clean path} $Q$ with ends $x,y\in V(F)$ satisfies $V(Q)\cap V(F)=\{x,y\}$. In particular, $Q$ may consist of a single edge.

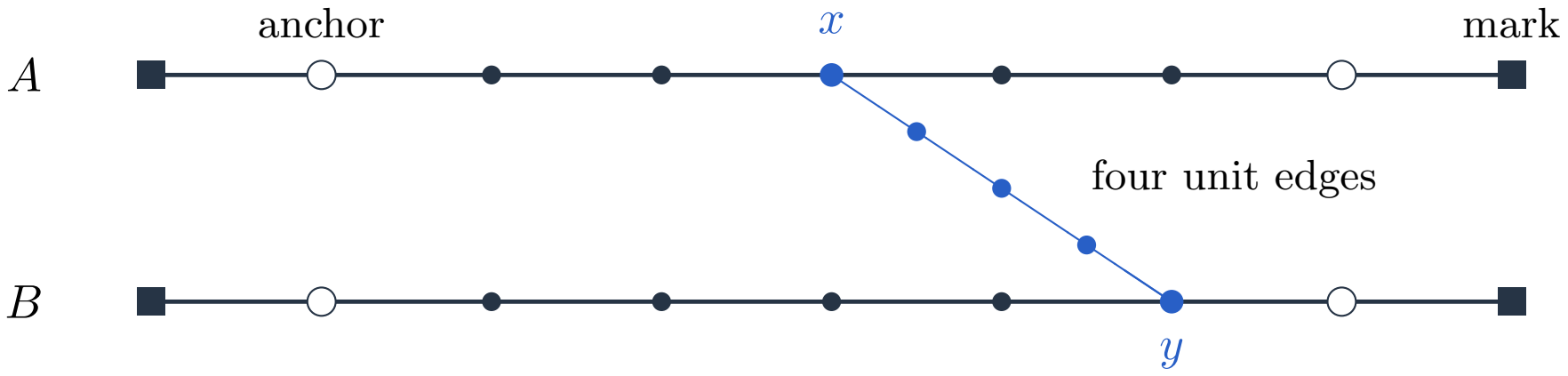
\begin{figure}[!t]
\centering
\begingroup
\setlength{\unitlength}{1pt}
\small
\begin{picture}(358,82)%
\put(3,65){\makebox(20,0){$A$}}%
\put(3,17){\makebox(20,0){$B$}}%
{\color{ink}%
\linethickness{0.9pt}%
\multiput(40,17)(0,48){2}{\line(1,0){288}}%
\multiput(37,14)(0,48){2}{\rule{6pt}{6pt}}%
\multiput(325,14)(0,48){2}{\rule{6pt}{6pt}}%
\multiput(112,17)(36,0){5}{\circle*{3.6}}%
\multiput(112,65)(36,0){5}{\circle*{3.6}}}%
{\color{white}%
\multiput(76,17)(0,48){2}{\circle*{6}}%
\multiput(292,17)(0,48){2}{\circle*{6}}}%
{\color{ink}%
\linethickness{0.9pt}%
\multiput(76,17)(0,48){2}{\circle{6}}%
\multiput(292,17)(0,48){2}{\circle{6}}}%
{\color{accent}%
\linethickness{1.2pt}%
\put(184,65){\line(3,-2){72}}%
\put(184,65){\circle*{5}}%
\multiput(202,53)(18,-12){3}{\circle*{4}}%
\put(256,17){\circle*{5}}%
\put(184,76){\makebox(0,0){$x$}}%
\put(256,6){\makebox(0,0){$y$}}}%
\put(239,43){\makebox(0,0)[l]{\footnotesize four unit edges}}%
\put(76,76){\makebox(0,0){\footnotesize anchor}}%
\put(328,76){\makebox(0,0){\footnotesize mark}}%
\end{picture}
\endgroup
\caption{Squares are marks and open circles are anchors. Let $I,J$ be the runs containing $x,y$ and $Q$ the blue path. With unit lengths the margins are $m_I(x)=3$ and $m_J(y)=1$, while the clean path costs four. Thus $c(Q)=4>\max\{3,1\}=3$. After deletion $D_A(x)=3$ and $D_B(x)=5$.}
\label{fig:cut}
\end{figure}

Partition the positions into two sides $A,B$ and mark positions in a set $M$. Call the maximal unmarked intervals \emph{runs}. The marks \emph{separate} the cut if every run lies on one side and, for runs $I,J$ on opposite sides, every clean path $Q$ joining $x\in I$ to $y\in J$ satisfies
\begin{equation}\label{eq:margin}
                    c(Q)>\max\{m_I(x),m_J(y)\}.
\end{equation}
Figure~\ref{fig:cut} illustrates the inequality. Sections~\ref{sec:intervals} and~\ref{sec:structure} prove the following theorem.

\begin{theorem}[Marked cuts]\label{th:cuts}
Let $F$ be a minimum vertex-disjoint linkage for $k\ge2$ pairs in a graph with positive lengths. There is a rooted binary tree with leaf set $V(F)$ in which every cut between the leaves below a node and all other leaves can be separated with at most
$(k+1)^{O(k)}(\ell(k)+1)^{O(1)}$ marks. The marks may change from node to node.
\end{theorem}

Call $d$ \emph{sufficient} for $F$ if such a tree exists with at most $d$ marks per cut. For a separated cut, we use the marks on the two sides as $M_A,M_B$ and the ends of the runs on each side as $S_A,S_B$ (a singleton run contributes its one vertex). Then every unmarked terminal is an anchor, and each nonterminal anchor is next to a mark along $F$. Each mark has at most two neighbors along its path, so $|S\setminus T|\le 2|M|$.

For a side $A$, write $F_A$ for the arcs of $F$ whose tails belong to $A$, including those leaving $A$. Thus $F=F_A\sqcup F_B$, and the tails of $F_A$ are $A\setminus\{t_1,\ldots,t_k\}$.

The next lemma shows that the region agrees with $A$ on the positions of $F$.

\begin{lemma}[Voronoi separation]\label{lem:voronoi}
If at most $d$ marks separate the cut, the indicated guess $g$ satisfies $A\subseteq U_g$ and $B\cap U_g=\varnothing$. Whenever $F_A\ne\varnothing$, it qualifies for $\mathsf T[|F_A|,g,\partial F_A]$.
\end{lemma}
\begin{proof}
Take $x\in A\setminus M$. Both ends of its run are $A$-anchors, so $D_A(x)<\infty$. If $D_B(x)$ is finite, let $P$ be a shortest path in $H-M$ from a $B$-anchor to $x$. Let $u$ be the first position of $A$ visited by $P$ and $z$ the last position of $B$ before $u$; then both are unmarked and lie in runs on opposite sides. The section $Q=P[z,u]$ is clean, since the choices of $z,u$ give $V(Q)\cap V(F)=\{z,u\}$. A nearest end of the run $I$ of $u$ is an $A$-anchor at distance $m_I(u)$ along $I$. Since $Q$ joins opposite runs, $D_A(u)\le m_I(u)<c(Q)$ by~\eqref{eq:margin}. Hence
\[
       D_A(x)\le D_A(u)+c(P[u,x])<c(Q)+c(P[u,x])\le c(P)=D_B(x).
\]
If $D_B(x)=\infty$, then $D_A(x)<\infty=D_B(x)$. For $x\in B\setminus M$, symmetry gives $D_B(x)<D_A(x)$ and hence $x\notin U_g$. For marks, $M_A\subseteq U_g$ and $M_B\cap U_g=\varnothing$ directly from the definition of $U_g$.

It remains to check the balance condition for $F_A$. Along each path, cancellation leaves at most one nonzero coordinate at a vertex, equal to $+1$ or $-1$. Different paths share no vertex. For a nonterminal $x\in P_i$ with predecessor $p$, cancellation gives $(\partial F_A)_{i,x}=\mathbf1_{x\in A}-\mathbf1_{p\in A}$, where $\mathbf1_{x\in A}$ equals $1$ if $x\in A$ and $0$ otherwise. Thus this coordinate is nonzero only when $p$ and $x$ lie on opposite sides. For example, $p\in A$ and $x\in B$ give $(\partial F_A)_{i,x}=-1$, while $p\in B$ and $x\in A$ give $+1$. Every crossing link has a marked end, and any unmarked end of a crossing link is a run end. Thus $\partial F_A$ is supported on $M\cup S$ as required.
\end{proof}

\begin{proposition}\label{prop:algorithm}
Given $d\ge k$, the dynamic program runs in time $v^{O(d)}\poly(\enc)$. It reports infeasibility if no linkage exists and returns an optimum if $d$ is sufficient for $F$.
\end{proposition}
\begin{proof}
By Lemma~\ref{lem:balance}, every recorded candidate yields a linkage. Suppose $F$ exists and fix a tree witnessing sufficiency. We delete the leaves corresponding to sinks, iteratively remove nodes with no surviving leaves below them and suppress nodes with only one child. At each remaining node, we use its original set $A$ of positions, including any deleted sinks below it. The surviving leaves below that node are precisely the tails of $F_A$, since each non-sink position has one outgoing arc in $F$ and each sink has none. Thus $F_A$ is nonempty at each remaining node, and deleting sink-only branches or suppressing one-child nodes does not discard any choice of $F$.

We now show that pruning preserves $F_A$ at every remaining node. Suppose Step~3 generates $F_A$ at a non-root node. By Lemma~\ref{lem:voronoi}, at the end of this size some entry holds a candidate $X$ with $\partial X=\partial F_A$ and $c(X)\le c(F_A)$ whose tails avoid $B$. Since the node is non-root, a surviving sibling subtree contains a non-sink position in $B$, so $F_B\ne\varnothing$. The tails of $F_B$ lie in $B$, so $D(X)\cap D(F_B)=\varnothing$. We may therefore combine it with $F_B$, obtaining
\[
  \partial(X\cup F_B)=\partial F_A+\partial F_B=b,
  \qquad c(X\cup F_B)\le c(F).
\]
Uniqueness gives $X\cup F_B=F$. Since $X\cap F_B=\varnothing$, it follows that $X=F\setminus F_B=F_A$. Note that the guesses at different nodes need not be nested.

We complete the proof by bottom-up induction on the tree. At each surviving leaf, the original position set contains exactly one non-sink position. Thus its $F_A$ consists of that position's single outgoing choice, which Step~3 generates. At an internal node, let $A_1,A_2$ be the original position sets of the two surviving children. Positions of $A$ outside $A_1\cup A_2$ belong to deleted sink-only branches and contribute no choices. Hence $F_A=F_{A_1}\sqcup F_{A_2}$ and $D(F_{A_1})\cap D(F_{A_2})=\varnothing$. At the root, the original position set contains every non-sink position, so its candidate is $F$. Induction therefore reaches $F$ at the root, where Step~3 records it. Thus Step~5 returns an optimum.

\subhead{Running time}
If $d>v$, we may cap $d$ at $v$, since marking every position separates every cut and $v^{O(v)}\le v^{O(d)}$. Then at most $3d$ vertex names specify the marks and nonterminal anchors, giving at most $(v+1)^{3d}$ choices for these names. Assigning the chosen vertices to $M_A,M_B,S_A,S_B$ and assigning each remaining terminal to a side gives at most $4^{3d}2^{2k}=2^{O(k+d)}$ possibilities. Since $|M\cup S|\le|M|+|S\setminus T|+|T|\le d+2d+2k$, there are at most $(2k+1)^{2k+3d}$ balances per guess. Thus the table has at most $v(v+1)^{3d}4^{3d}2^{2k}(2k+1)^{2k+3d}=v^{O(d)}$ entries, since $k\le d$ and $2k\le v$. Trying all pairs of entries and testing each union against all guesses still takes $v^{O(d)}\poly(\enc)$ time, including the bit cost of distances and sums.
\end{proof}

\section{From separators to marked cuts}\label{sec:intervals}
Let $H$ be a graph with positive lengths and let $F=P_1\cup\cdots\cup P_k$ be a minimum vertex-disjoint linkage. To construct the tree and its marks, we add edges representing short clean paths to $F$, keeping two lists of edges per ordered pair of paths. A separator of the resulting graph $R$, together with a few more marks for omitted edges, will then separate each cut in the sense of Section~\ref{sec:correctness}.

\subsection{Short connections between paths}\label{sec:contacts}
A clean path $Q$ with both ends $x,y$ on one $P_i$ satisfies $c(Q)\ge c(P_i[x,y])$, since replacing the section by $Q$ would otherwise give a cheaper linkage. If its ends $x\in I$ and $y\in J$ lie in distinct runs, the section $P_i[x,y]$ passes a marked position between them. Thus $c(P_i[x,y])>m_I(x)+m_J(y)$. We may therefore focus on different paths.

For an ordered pair $e=(x,y)$ with $x\in P_i$, $y\in P_j$ and $i\ne j$, we fix a shortest clean path $Q_e$ from $x$ to $y$ if one exists. If $s_e=c(Q_e)\le m_{P_i}(x)$, we call $e$ a \emph{contact} with source $x$, target $y$ and witness $Q_e$. Since $s_e\le m_{P_i}(x)$, both ends of $P_i$ are at distance at least $s_e$ from $x$ along $P_i$. We then extend in each direction to the first position at distance at least $s_e$, denoting the resulting closed interval by $I_e$ and calling $I_e\cup\{y\}$ the \emph{support} of $e$. For any run $I$ containing $x$,
\[
                         s_e\le m_I(x)\quad\Longleftrightarrow\quad I_e\subseteq I .
\]
If a clean path $Q$ from $x\in I$ to $y\in J$ in opposite runs on different paths violates~\eqref{eq:margin}, interchange its ends and their runs if needed so that $c(Q)\le m_I(x)$. Then, for $e=(x,y)$ with $I\subseteq P_i$, we have $s_e=c(Q_e)\le c(Q)\le m_I(x)\le m_{P_i}(x)$, so $e$ is a contact with $I_e\subseteq I$. Conversely, a contact with $I_e\subseteq I$ and $y\in J$ for runs $I,J$ on opposite sides has $c(Q_e)=s_e\le m_I(x)$, so its witness violates~\eqref{eq:margin}. In Figure~\ref{fig:cut}, reducing the blue path cost to three gives a contact $(x,y)$ whose interval is the top run.

Represent $e$ by the undirected edge $xy$, called a \emph{jump}. Two contacts $e,f$ \emph{conflict} if $I_e\cup V(Q_e)$ meets $I_f\cup V(Q_f)$. Conflicts arise either from intersecting supports on $F$ or from witnesses meeting outside $F$.

\begin{lemma}\label{lem:vital}
Adding the jumps of any conflict-free set of contacts to $F$ leaves $F$ vital.
\end{lemma}
\begin{proof}
We give the source of each jump an allowance $s_e$ and its target allowance zero. On any one path, any two distinct jump ends are then farther apart than the sum of their allowances. Indeed, their respective parts of the supports are disjoint, and at least one positive-length link separates them.

Suppose another linkage for the same pairs exists in the augmented graph. It must use a jump, since otherwise it would lie in $F$, whose only linkage for these pairs is $F$ itself. On each $P_i$, we list all the positions visited by this linkage, including both terminals. Between consecutive listed positions, the section of $P_i$ is either a single used link or entirely omitted. At each listed position, the old and new degrees agree, even at terminals, so the number of incident omitted sections equals the number of incident used jumps. Because conflict-free contacts have disjoint supports, each position is incident to at most one jump, and therefore each used jump end is incident to exactly one omitted section. Since each omitted section has two jump ends, summing their distance inequalities counts the allowance of each used jump end once. Writing $J^{\prime}$ for the nonempty set of used jumps, the omitted sections have total cost $\sum_{S\text{ omitted}}c(S)>\sum_{e\in J^{\prime}}s_e=\sum_{e\in J^{\prime}}c(Q_e)$. The used jumps have mutually disjoint witnesses with interiors outside $F$. Replacing them by their witnesses gives a shorter linkage in $H$, a contradiction.
\end{proof}

Before selecting the lists, we observe that two contacts from $P_i$ to $P_j$ with disjoint supports cannot conflict. If the witnesses of contacts $e,f$ met off $F$, their initial portions would give a clean walk between their sources of cost at most $s_e+s_f$. Writing $x_e,x_f$ for the sources, their disjoint source intervals and positive link lengths give $c(P_i[x_e,x_f])>s_e+s_f$. Erasing cycles gives a shortcut on the source path, contradicting optimality.

\subsection{Keeping two lists per ordered pair}\label{sec:lists}
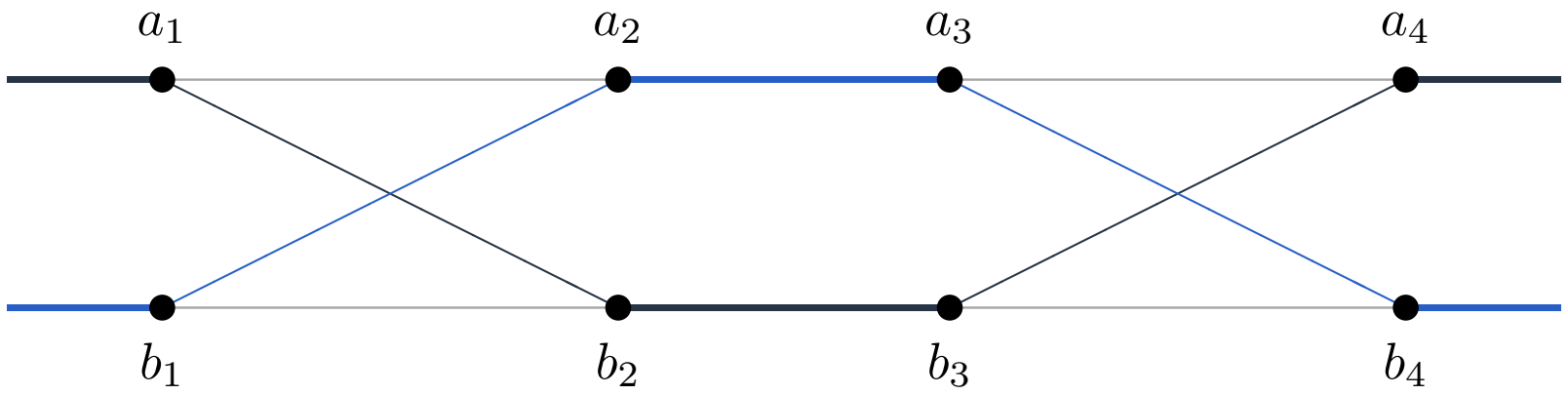
\begin{figure}[!t]
\centering
\begingroup
\setlength{\unitlength}{1pt}
\begin{picture}(316,79)%
\small%
\linethickness{0.45pt}%
{\color[gray]{.65}%
\multiput(38,17)(0,44){2}{\line(1,0){240}}}%
{\color{ink}\linethickness{1.25pt}%
\put(8,61){\line(1,0){30}}%
\put(38,61){\line(2,-1){88}}%
\put(126,17){\line(1,0){64}}%
\put(190,17){\line(2,1){88}}%
\put(278,61){\line(1,0){30}}}%
{\color{accent}\linethickness{1.25pt}%
\put(8,17){\line(1,0){30}}%
\put(38,17){\line(2,1){88}}%
\put(126,61){\line(1,0){64}}%
\put(190,61){\line(2,-1){88}}%
\put(278,17){\line(1,0){30}}}%
\multiput(38,17)(0,44){2}{\circle*{4.8}}%
\multiput(126,17)(0,44){2}{\circle*{4.8}}%
\multiput(190,17)(0,44){2}{\circle*{4.8}}%
\multiput(278,17)(0,44){2}{\circle*{4.8}}%
\put(38,71){\makebox(0,0){$a_1$}}%
\put(126,71){\makebox(0,0){$a_2$}}%
\put(190,71){\makebox(0,0){$a_3$}}%
\put(278,71){\makebox(0,0){$a_4$}}%
\put(38,6){\makebox(0,0){$b_1$}}%
\put(126,6){\makebox(0,0){$b_2$}}%
\put(190,6){\makebox(0,0){$b_3$}}%
\put(278,6){\makebox(0,0){$b_4$}}%
\end{picture}
\endgroup
\caption{The exchange for ranks $2,1,4,3$. The upper path visits $a_1,b_2,b_3,a_4$ and the lower one visits $b_1,a_2,a_3,b_4$. Crossing jumps do not meet. Outside the picture both paths are unchanged.}
\label{fig:swap}
\end{figure}

We now fix an ordered pair of paths and read four contacts with disjoint supports in source order. By the preceding observation, these contacts are conflict-free. Their targets cannot have ranks $2,1,4,3$ along the target path, since the exchange in Figure~\ref{fig:swap} would contradict Lemma~\ref{lem:vital}. Reversing the target order changes the ranks $3,4,1,2$ to $2,1,4,3$, so it also excludes $3,4,1,2$.

A \emph{chain} is a sequence of contacts with disjoint source intervals in order and strictly increasing targets. Fix an orientation of each path. For each ordered pair of distinct paths, keep a longest chain using the fixed source order and each of the two target orders. This gives $q=2k(k-1)$ lists, some possibly empty. Let $R$ be the simple graph obtained by adding all their jumps to $F$.

For intervals $U,V$ on the two paths, the rectangle $U\times V$ consists of the contacts $e=(x,y)$ with $I_e\subseteq U$ and $y\in V$.

\begin{lemma}\label{lem:miss}
If a retained chain misses $U\times V$, every chain in that rectangle in the same orders has size at most twelve.
\end{lemma}
\begin{proof}
Suppose $e_1,\ldots,e_f$ form a chain in the rectangle with $f>12$. Write $I_j=I_{e_j}$ and let $y_j$ be the target of $e_j$. We make room in the retained chain for the block $e_3,\ldots,e_{f-2}$ of size $f-4>8$.

\subhead{Intervals outside $U$}
First, we delete at most two retained intervals that meet $U$ without lying inside it, since each contains an endpoint of $U$ and the retained intervals are pairwise disjoint. Among retained intervals strictly before $U$, at most one has target after $y_2$. Indeed, two such retained contacts come before $e_1,e_2$ in source order, while both of their targets lie after $y_2$; because their targets are increasing within each chain, the four target ranks are $3,4,1,2$, a forbidden pattern. We delete this exception and, symmetrically, the possible contact strictly after $U$ with target before $y_{f-1}$.

\subhead{Intervals inside $U$}
Next, consider the retained intervals inside $U$; their targets lie outside $V$. Among those with targets before $V$, we delete the contacts whose intervals do not lie strictly before $I_3$. At most one of these intervals meets $I_2$, since it must contain the last position of $I_2$ as well as a position at or after the start of $I_3$. Moreover, if two such retained intervals lay strictly after $I_2$, their contacts would follow $e_1,e_2$ in source order, while their targets lie before $V$, hence before $y_1,y_2$, giving target ranks $3,4,1,2$. Thus at most one lies strictly after $I_2$. Reversing both orders handles targets after $V$ with at most two more deletions, removing those whose intervals do not lie strictly after $I_{f-2}$.

Combining both cases, each remaining contact precedes the block in both orders or follows it in both. The deletions total at most $2+2+2+2=8$: two intervals meeting the boundary of $U$, two exceptions outside $U$, and two for each side of $V$ among intervals inside $U$. Inserting $f-4>8$ contacts therefore contradicts the choice of a longest chain.
\end{proof}

\subsection{From a tree decomposition to a merge order}\label{sec:transfer}
Let $\bag(R)=\tw(R)+1$ be the least possible maximum bag size in a tree decomposition of $R$. The bags containing each vertex form a nonempty subtree, and each edge has both ends in some bag.

\begin{proposition}\label{prop:marks}
If $\bag(R)\le w$, then $w+288(k+w)^2$ marks per cut suffice in Theorem~\ref{th:cuts}.
\end{proposition}
\begin{proof}
Start from a tree decomposition with bags of size at most $w$. We attach a leaf for each position to a bag containing it, copying that bag to the leaf, and then split nodes of degree above three into trees of copies of their bags so that all degrees are at most three. Next, we take the minimal subtree joining the new leaves, whose leaves are precisely the new leaves indexed by $V(F)$, suppress degree-two nodes and root at a subdivided edge. Each non-root cut corresponds to a path in the expanded tree before suppression. Choose an edge of this path and mark all positions in one of its end bags. A bag covering a crossing edge lies on one side of the chosen tree edge. The subtree of the endpoint whose leaf is on the other side must cross that tree edge, so the chosen end bag contains that endpoint.

We next add marks to handle the remaining short connections. Before marking, the $k$ paths form $k$ runs. Deleting one position increases the number of runs by at most one, so deleting at most $w$ positions leaves at most $k+w$ runs. Each lies on one side since all links are in $R$. Fix runs $U,V$ on opposite sides on different paths, in this order. Both retained chains for these paths miss $U\times V$, since a retained jump there would cross with both ends unmarked.

To bound the number of marks needed for $U\times V$, we claim that at most $12^2$ contacts of the rectangle can have pairwise disjoint supports. Indeed, reading such contacts in source order, their targets are distinct because their supports are disjoint. We label each target by the lengths of the longest increasing and decreasing subsequences ending there; each label lies in $[12]^2$ by Lemma~\ref{lem:miss}. For two targets in source order, if their order on the target path is increasing, the increasing-subsequence length at the later target is larger, while otherwise its decreasing-subsequence length is larger. Thus their labels differ, giving at most $12^2$ contacts.

To hit all supports in the rectangle, we repeatedly choose a remaining contact whose interval ends earliest, mark that right endpoint and its target, and then discard all contacts hit by either mark. Since a remaining interval ends no earlier than the chosen interval, if the intervals met, the remaining one would contain the chosen right endpoint and would have been discarded. Its target also differs from the chosen target, and as the intervals and targets lie on different paths, the two supports are disjoint. Thus the chosen supports are pairwise disjoint and we use at most $2\cdot12^2=288$ marks. We repeat this step for all ordered pairs of opposite runs on different paths, using the original runs throughout. Since further marks only shrink or split runs, a surviving violation would give an unhit support in one of the original rectangles. If $r_A,r_B$ count the runs on the two sides, then $r_A+r_B\le k+w$. Hence there are at most $2r_Ar_B\le(k+w)^2$ ordered pairs of opposite runs, and thus at most $(k+w)^2$ rectangles. The root cut needs no marks, since one side is empty.
\end{proof}

\section{Bounding the number of marks}\label{sec:structure}
To complete the proof of Theorem~\ref{th:cuts}, it remains to bound $\bag(R)$. If a jump appears in more than one list, we keep one occurrence of each jump, assigning it to one list and using the contact and witness of that occurrence; this leaves $R$ unchanged. A linkage in $R$ is \emph{admissible} if it uses no two conflicting jumps. By Lemma~\ref{lem:vital}, $F$ is the unique admissible linkage for its pairs, even among linkages allowed to omit positions.

\subhead{The role of conflicts}
The graph $R$ may admit other linkages. For example, put a terminal at each end of each row in Figure~\ref{fig:swap}, and give the terminal links length ten, the inner links length one and the diagonals length four. The terminal links are compulsory, and a path leaving its row must use at least two diagonals, costing more than all six inner links; thus the rows are optimal. However, each diagonal yields contacts in both directions whose intervals cover the entire source row. Indeed, every inner vertex is within distance three of every other inner vertex on its row, while each terminal link has length ten, so the first position at distance at least four in either direction from an inner vertex is a terminal. Therefore, each list has maximum chain size one, and each of the four lists can keep a different diagonal, permitting the exchange in the figure.

\subsection{Counting conflicts}
Although conflicts may permit other linkages in $R$, we can bound how many occur. Each list is conflict-free by Section~\ref{sec:contacts}. We count conflicts between lists by charging one of the two jumps.

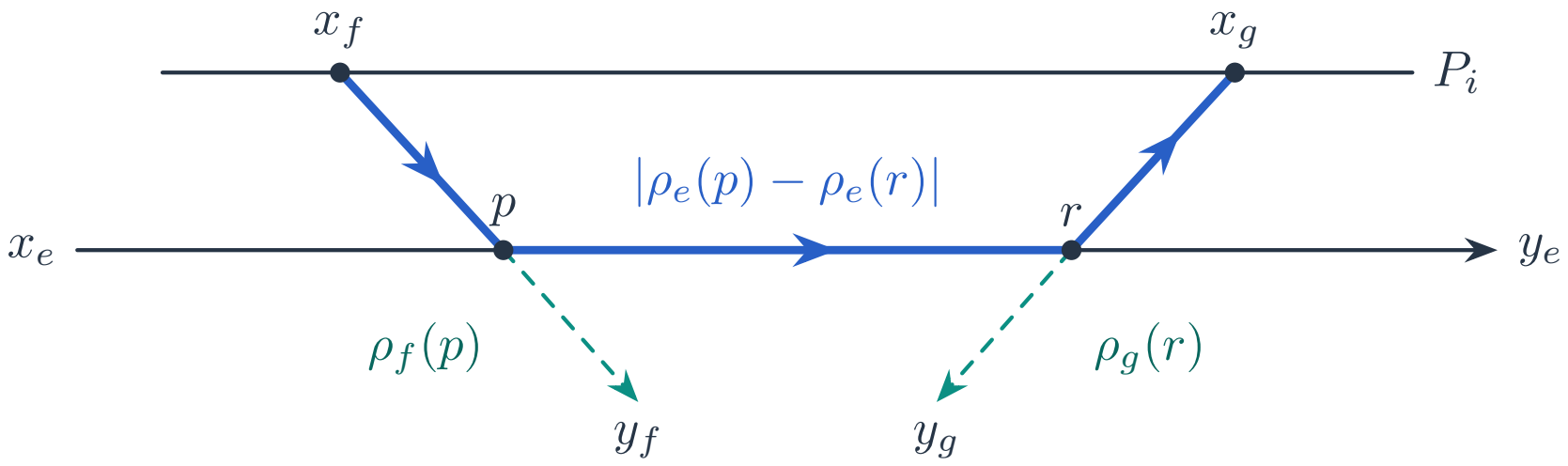
\begin{figure}[!t]
\centering
\begin{tikzpicture}[x=1cm,y=1cm,font=\small,>=Stealth,line cap=round,line join=round]
\draw[ink,thick] (.6,1.25)--(9.4,1.25) node[right] {$P_i$};
\draw[ink,thick,->] (0,0) node[left] {$x_e$}--(10,0) node[right] {$y_e$};
\draw[bccTeal,thick,dashed,->] (3,0)--(3.95,-1.07) node[below,ink] {$y_f$};
\draw[bccTeal,thick,dashed,->] (7,0)--(6.05,-1.07) node[below,ink] {$y_g$};
\draw[bccBlue,line width=1.65pt] (1.85,1.25)--(3,0)--(7,0)--(8.15,1.25);
\draw[bccBlue,->,line width=1.3pt] (2.05,1.0326)--(2.58,.4565);
\draw[bccBlue,->,line width=1.3pt] (4.7,0)--(5.35,0);
\draw[bccBlue,->,line width=1.3pt] (7.14,.1522)--(7.77,.837);
\foreach \x/\lab in {1.85/x_f,8.15/x_g}
  \fill[ink] (\x,1.25) circle (2pt) node[above=1pt] {$\lab$};
\foreach \x/\lab in {3/p,7/r}
  \fill[ink] (\x,0) circle (2pt) node[above=1pt] {$\lab$};
\node[text=bccBlue] at (5,.48) {$|\rho_e(p)-\rho_e(r)|$};
\node[text=bccTeal!72!black] at (2.45,-.69) {$\rho_f(p)$};
\node[text=bccTeal!72!black] at (7.55,-.69) {$\rho_g(r)$};
\end{tikzpicture}
\caption{If $e$ receives two charges from one list, the blue walk shortcuts the section from $x_f$ to $x_g$. The unused dashed portions together pay for the middle of the walk.}
\label{fig:conflict}
\end{figure}

\begin{lemma}\label{lem:sparse}
Every set of $a$ jumps of $R$ contains at most $3qa$ conflicting pairs.
\end{lemma}
\begin{proof}
We restrict the lists to the given jumps and fix two different lists, charging each conflicting pair once. For an intersection on $F$, we choose two intersecting parts of the supports, each part being a source interval or a target treated as a singleton interval, and charge the jump whose part starts later along its path, breaking ties arbitrarily. Then the other part contains this starting point. The support parts in a fixed list are pairwise disjoint, so at most one part in that list contains this point. Against a fixed list each jump can receive at most two such charges, one per part.

For any remaining conflict, the witnesses meet off $F$. Write $\rho_e(p)$ for the remaining length of $Q_e$ from $p$ to its target; we choose one meeting point and charge the witness with smaller remaining length, breaking ties arbitrarily. Write $x_f$ for the source of a contact $f$, and suppose $e$ receives charges from two distinct jumps $f,g$ in the other list at $p,r$, respectively. Consider the walk from the source $x_f$ along $Q_f$ to $p$, along $Q_e$ to $r$, and backwards along $Q_g$ to $x_g$ (Figure~\ref{fig:conflict}). Both $p$ and $r$ lie on $Q_e$, so their remaining lengths to its target differ by the length of the section between them. The middle section costs
\[
      |\rho_e(p)-\rho_e(r)|\le \rho_e(p)+\rho_e(r)\le \rho_f(p)+\rho_g(r).
\]
The first and last sections cost $s_f-\rho_f(p)$ and $s_g-\rho_g(r)$. Together with the middle section, the walk costs at most $(s_f-\rho_f(p))+(\rho_f(p)+\rho_g(r))+(s_g-\rho_g(r))=s_f+s_g$. The interior of the constructed walk avoids $F$, since the witness interiors avoid $F$ and $p,r\notin V(F)$. Erasing cycles therefore gives a clean path of cost at most $s_f+s_g$. However, the two sources lie on the same path, at distance strictly greater than $s_f+s_g$ because their intervals are disjoint, contradicting optimality. Thus each of the $a$ jumps receives at most $2+1$ charges from each of the other $q-1$ lists. Since every conflicting pair is charged once, there are at most $3(q-1)a$ conflicts.
\end{proof}

\subsection{A grid of nonconflicting jumps}\label{sec:width}
\begin{lemma}[Grid lemma]\label{lem:grid}
There are absolute positive integers $a,b$ such that, for all $k,h\ge2$, if $\bag(R)>(k+1)^{ak}h^b$, then $F$ contains $h$ disjoint oriented subpaths called rows, each partitioned in order into $h$ nonempty consecutive intervals. For each pair of consecutive rows and each $j\in\{1,\ldots,h\}$, a jump joins their $j$th intervals. The $h(h-1)$ jumps can be chosen without conflicts.
\end{lemma}
\begin{proof}
We apply the Grid Lemma of \citet[Lemma~1(i)]{journal:zhao:HEXAGON:26}: the linkage $F$ spans $R$ and is the unique admissible linkage by Lemma~\ref{lem:vital}. By Lemma~\ref{lem:sparse}, every set of $t$ jumps contains at most $3qt=\lambda t$ conflicting pairs, where $\lambda=3q=6k(k-1)$. For the absolute constants $a_0,b$ in the cited lemma, $k+\lambda+1=6k^2-5k+1\le(k+1)^3$, so the threshold satisfies $(k+\lambda+1)^{a_0 k}h^b\le(k+1)^{3a_0 k}h^b$. Thus $a=3a_0$ suffices.
\end{proof}

\subhead{A small graph with a vital linkage}
Keep $F$ and just the selected jumps; then Lemma~\ref{lem:vital} makes $F$ vital. On each path, we retain only terminals and jump ends, joining successive retained positions by an edge. The retained jumps have distinct endpoint pairs because $R$ is simple and all jump ends are retained, and they join different paths, so they cannot duplicate an edge created along one path. Thus the graph stays simple. Vitality persists because any alternative linkage expands along the suppressed sections, whose interiors are disjoint and contain no jump end.

The compressed graph retains at most $2k$ terminals and the two ends of each of the $h(h-1)$ selected jumps, so it has at most $2k+2h(h-1)$ vertices. Each interval still contains a jump end, since $h\ge2$ and every interval is incident to a selected jump. After each interval is contracted, links between consecutive intervals in a row give the horizontal grid edges, and the selected jumps between consecutive rows give the vertical grid edges. Thus the compressed graph has an $h\times h$ grid minor. Hence the treewidth is at least $h-1$. Indeed, the unions of a row and a column in the grid are connected and pairwise intersect, and any set of fewer than $h$ vertices misses some row and some column, so it misses the union of that row and column. The bound then follows from bramble duality \citep{journal:seymour:JCTB:93} and minor monotonicity.

\smallskip\noindent\textbf{\emph{Proof of Theorem~\ref{th:cuts}.}}\quad
Set $h=\ell(k)+2$. If the threshold in Lemma~\ref{lem:grid} were exceeded, the compressed graph would have treewidth at least $\ell(k)+1$, contradicting the definition of $\ell(k)$. Thus
$\bag(R)\le (k+1)^{ak}(\ell(k)+2)^b$.
With $w=(k+1)^{ak}(\ell(k)+2)^b$, Proposition~\ref{prop:marks} gives at most $w+288(k+w)^2=(k+1)^{O(k)}(\ell(k)+1)^{O(1)}$ marks per cut.\hfill$\square$\par

\section{The running time}\label{sec:uniform}
\subsection{Computing a sufficient bound}\label{sec:quant}
For $h=2,\ldots,v$, test whether some simple graph on at most $2k+2h(h-1)$ vertices has both a vital linkage of at most $k$ paths and an $h\times h$ grid minor. We enumerate graphs, terminal pairs and edge sets to test vitality, checking for alternative linkages even if they omit vertices. For the minor, we assign each vertex to at most one grid vertex, leaving it unused otherwise, and then check that the assigned sets are nonempty and connected, with an edge between the sets of any two adjacent grid vertices. The graphs have at most $2k+2h(h-1)=O(k+h^2)$ vertices. Enumerating their edge sets, terminal pairs and linkage edge sets, together with the grid assignments, takes $2^{O((k+h^2)^2)}$ time per test.

We now show that this search yields a valid bound $w$. At the first failure, we set $w=\min\{v,(k+1)^{ak}h^b\}$, using the fixed absolute constants of Lemma~\ref{lem:grid}; if all tests succeed, we put $w=v$. On feasible instances, $V(R)=V(F)\subseteq V(H)$, so the one-bag decomposition gives $\bag(R)\le|V(R)|\le v$. A failed test also gives $\bag(R)\le(k+1)^{ak}h^b$, since otherwise Section~\ref{sec:width} supplies a graph passing the test; thus $\bag(R)\le w$ in both cases. Every successful test supplies a graph $G^{\prime}$ with a vital linkage of at most $k$ paths and an $h\times h$ grid minor, so $\ell(k)\ge\tw(G^{\prime})\ge h-1$. Hence a failure occurs by $h=\ell(k)+2$ if the search reaches that value, while if all tests through $v$ succeed, then $v\le\ell(k)+1$. Thus $w\le (k+1)^{ak}(\ell(k)+2)^b$ in either case.

\smallskip\noindent\textbf{\emph{Proof of Theorem~\ref{th:main}.}}\quad
If Step~1 does not terminate early, then $k\ge2$ and $v\ge2k$. We compute $w$ and set $d=\min\{v,w+288(k+w)^2\}$; both terms are at least $k$, so $d\ge k$. Proposition~\ref{prop:marks} then makes $d$ sufficient whenever a linkage exists, since we can always mark every position, and Proposition~\ref{prop:algorithm} gives correctness.

For the running time, computing $w$ takes $2^{(k+\ell(k)+1)^{O(1)}}\poly(\enc)$ time. Since $d\le w+288(k+w)^2$, the bound on $w$ gives $d\le(k+1)^{O(k)}(\ell(k)+1)^{O(1)}$. The table therefore takes $v^{O(d)}\poly(\enc)$ time. Both fit the claimed bound since $N\ge2$ and $v\le3N\le N^3$. In the MS-E-DP, removing pairs cannot increase the bound: the graphs with a vital linkage of at most $k^{\prime}$ paths are also included in the definition of $\ell(k)$ whenever $k^{\prime}\le k$. Since $n\ge2$ and $v\le kn^2$, we have $v^{O(d)}\le n^{O(d)(2+\log_2 k)}$. The extra $O(1+\log k)$ factor in the exponent is absorbed by the stated parameter bound, so the same time bound holds with $n$ in place of $N$.\hfill$\square$\par

\subsection{A lower bound on the number of marks}\label{sec:converse}
We show that a linear dependence on $\ell(k)$ in the number of marks is unavoidable. We fix $k\ge2$. If $d$ marks per cut suffice in Theorem~\ref{th:cuts} for all instances with $k$ pairs, then $\ell(k)+1\le9d$. In particular, $d\ge1$: a cut separating the ends of a link requires a mark, since otherwise the run containing one end would also contain the other. Since a single edge has a vital linkage of one path, we have $\ell(k)\ge1$. Adding isolated edges to a graph attaining $\ell(k)$ preserves its treewidth and extends its vital linkage, allowing us to obtain exactly $k$ paths. Let $J$ be the resulting graph, and extend each path to a new leaf at either end, moving its terminals to these leaves. We give links length two and other edges length one. Since every new terminal is a leaf, any linkage for the extended pairs must use its incident new edge, and removing these edges gives a linkage for the original pairs in $J$. Uniqueness in $J$ therefore makes the extended linkage unique, hence optimal.

Restrict the tree for the extended linkage to the minimal subtree joining the leaves for $V(J)$. Each tree edge inherits the cut $(A\cap V(J),B\cap V(J))$ and the marks of the corresponding cut $(A,B)$ of the extended linkage. The marks and their neighbors along the linkage cover all crossing edges of $J$. Indeed, crossing links have a marked end, while an unmarked original vertex $x$ with no marked neighbor is internal to its run $I$ because of the added leaves. Both links incident to $x$ therefore lie in $I$ and have length two, so $m_I(x)\ge2$. Consequently, a length-one edge $xy$ to an unmarked vertex $y$ in a run on the other side would satisfy $c(xy)=1<m_I(x)$, contradicting~\eqref{eq:margin}; if instead $y$ is marked, the edge is already covered by the marks. Each mark has at most two neighbors along the linkage. Thus intersecting $V(J)$ with the set consisting of the marks $M$ and their linkage neighbors gives a cover in $V(J)$ of size at most $3|M|\le3d$.

To bound $\tw(J)$ using these covers, fix a \emph{bramble} in $J$, a family of nonempty connected sets that pairwise intersect or have an edge between them. Unless some cover hits the whole bramble, orient each tree edge toward the side containing all members avoiding its cover. Indeed, a connected bramble member avoiding the cover lies entirely on one side, and two such members on opposite sides could neither intersect nor have an edge between them, since the cover hits every crossing edge. Their pairwise touching therefore places all members avoiding the cover on the same side. The orientation has a node of out-degree zero because the tree is finite and acyclic. Fix such a node. If it is internal, suppose a bramble member avoided all covers incident to it; then by the orientations, the member would lie on its side of every incident cut. Any vertex of this nonempty member corresponds to a tree leaf, but no leaf lies on all these sides, so the at most three incident covers together hit every member. If the node is a leaf, we use its incident cover and the leaf vertex, giving at most $3d+1\le9d$ vertices. Thus $9d$ vertices suffice. Bramble duality \citep{journal:seymour:JCTB:93} gives $\bag(J)\le9d$, and $\bag(J)=\tw(J)+1=\ell(k)+1$.

\section*{Acknowledgement}
OpenAI's ChatGPT (GPT-6.2 and GPT-6.3) was used for research exploration, proof checking, and manuscript preparation.
The authors independently verified the results, reorganized the paper's structure, rewrote the manuscript, and take full responsibility for its content.

\end{document}